\documentclass[11pt]{article}
\usepackage[a4paper,margin=26mm,headheight=14pt]{geometry}
\usepackage[T1]{fontenc}
\usepackage{lmodern,amsmath,amssymb,amsthm,microtype,xcolor}
\definecolor{ink}{HTML}{173F59}
\definecolor{teal}{HTML}{006961}
\usepackage[colorlinks=true,linkcolor=ink,citecolor=teal,urlcolor=teal]{hyperref}
\newcommand{\papertitle}{Faster Min\textendash{}Max Matrix Multiplication}
\hypersetup{pdftitle={\papertitle},
  pdfauthor={Przemys\l{}aw Uzna\'{n}ski},pdfdisplaydoctitle=true,bookmarksnumbered=true}
\newtheorem{theorem}{Theorem}[section]
\newtheorem{lemma}[theorem]{Lemma}
\newtheorem{corollary}[theorem]{Corollary}
\newcommand{\ceil}[1]{\left\lceil #1\right\rceil}
\newcommand{\ind}[1]{[\,#1\,]}
\DeclareMathOperator{\nnz}{nnz}
\newcommand{\arxivref}[1]{\href{https://arxiv.org/abs/#1}{arXiv:#1}}
\newcommand{\etalchar}[1]{$^{#1}$}
\allowdisplaybreaks[1]
\title{\bfseries \papertitle}
\author{Przemys\l{}aw Uzna\'{n}ski\\[2pt]\small Pathway}
\date{\small 13 December 2026}
\begin{document}
\maketitle
\begin{abstract}
We compute the square min--max product with witnesses in deterministic
time \(O(n^{(\omega+3)/2-\varepsilon})\) for some \(\varepsilon>0\),
where \(\omega\) is the exponent of ordinary matrix multiplication.
The previous state of the art was Duan and Pettie's exponent
\((\omega+3)/2\).
For \(n^a\times n^b\) by \(n^b\times n^c\) matrices we improve the
exponent \((a+b+c+\omega(a,b,c))/2\) by a positive constant for every
fixed \(a,b,c>0\). The saving is uniform when the smallest dimension
is at least a fixed positive power of the largest.

Our main tool is a deterministic data structure for querying entries
of an ordinary matrix product. Let \(A\) and \(B\) be Boolean matrices
of sizes \(n\times\sqrt n\) and \(\sqrt n\times n\).
For every fixed \(\xi>0\) there is a \(\sigma>0\) such that after
\(O(n^{2-\sigma})\) preprocessing time, each adaptive query \((i,j)\)
returns the exact integer \((AB)_{ij}\) in \(O(n^\xi)\) time.
Splitting the middle dimension into blocks extends this guarantee to
width \(n^{1/2+\tau}\) for some \(\tau>0\) depending on \(\xi\).
\end{abstract}

\section{Introduction}

Consider paths from \(i\) to \(j\) through a vertex \(k\). Reachability
asks whether both subpaths exist for some \(k\), giving Boolean matrix
multiplication. Shortest paths minimize the sum of the two lengths
over \(k\) (min--plus). Widest paths maximize the smaller of the two
capacities (max--min). In a three-layer graph with capacity matrices
\(A\) and \(B\) between successive layers, the widest-path values between
the outer layers are exactly the max--min product of \(A\) and \(B\).
Repeated max--min squaring gives all-pairs bottleneck values in general
graphs~\cite{DuanPettie2009BottleneckProducts}.

For Boolean inputs, testing each entry of the ordinary product for
positivity gives the Boolean product at exponent \(\omega\).
Several related problems have \emph{intermediate complexity} in the
sense that their best known time bounds lie between \(n^\omega\) and
\(n^3\) by polynomial factors. Examples include dominance and Hamming
products, all-pairs shortest paths in unweighted directed graphs,
and finding one lowest common ancestor per pair in a DAG%
~\cite{grandoni-et-al-2021-all-pairs-lca,lincoln-polak-williams-2020}.
For the min--max product, obtained from max--min by reversing the
order, we improve on the previous exponent \((\omega+3)/2\).

\paragraph{Problem and results.}
Write \([n]=\{1,\ldots,n\}\). Given an \(n_1\times n_2\) matrix \(A\)
and an \(n_2\times n_3\) matrix \(B\) over a common totally ordered
set, we seek their min--max product \(C=A\star B\), where
\[
          C_{ij}=\min_{k\in[n_2]}\max\{A_{ik},B_{kj}\},
          \qquad (i,j)\in[n_1]\times[n_3],
\]
and a witness \(k\) attaining each minimum. We count key comparisons
and operations on logarithmic-size words.

\begin{theorem}[Square matrices]\label{thm:main}
For \(n_1=n_2=n_3=n\) there is an absolute \(\varepsilon>0\) such that the min--max
product with witnesses takes deterministic worst-case time
\(O(n^{21/8-\varepsilon})\).
\end{theorem}

Shape \((a,b,c)\) means \((n_1,n_2,n_3)=(n^a,n^b,n^c)\), rounded up.
Write \(\omega(a,b,c)\) for the exponent of ordinary matrix multiplication
of this shape and \(\omega=\omega(1,1,1)\).
Duan and Pettie~\cite[Theorem~3.3]{DuanPettie2009BottleneckProducts}
obtain exponent \((\omega+3)/2\), now \(21/8\) since
\(\omega=9/4\)~\cite{openai-2026-exact-matrix-exponents}.
For rectangular matrices, Saggi and Sapir~\cite[Corollary~6.9]{saggi-sapir-2026-apasp}
obtain exponent \((a+b+c+\omega(a,b,c))/2\).

\begin{theorem}[Rectangular matrices]\label{thm:rect}
For every fixed \(a,b,c>0\) there is an \(\varepsilon(a,b,c)>0\)
such that the min--max product with witnesses on shape \((a,b,c)\)
takes deterministic worst-case time
\[
         O\big(n^{(a+b+c+\omega(a,b,c))/2-\varepsilon(a,b,c)}\big).
\]
Moreover, let \(N=\max_i n_i\ge2\) and
\((a,b,c)=(\log_N n_1,\log_N n_2,\log_N n_3)\).
For each fixed \(0<\lambda\le1\), a single deterministic algorithm
computes the product and witnesses whenever \(\min_i n_i\ge N^\lambda\) in time
\[
      O_\lambda\big(N^{(a+b+c+\omega(a,b,c))/2-\varepsilon_\lambda}\big)
\]
for some constant \(\varepsilon_\lambda>0\) depending only on \(\lambda\).
\end{theorem}

\paragraph{From value buckets to entry queries.}
For a common threshold \(t\), one ordinary product tests all \(n^2\)
entries of the square min--max product at once, since
\[
 C_{ij}\le t \quad\Longleftrightarrow\quad
 \sum_{k=1}^n \ind{A_{ik}\le t}\ind{B_{kj}\le t}>0.
\]
Rank the entries of both inputs together, breaking ties by position,
and split the ranks into \(r\) nearly equal buckets. Testing the last
rank of each bucket locates the bucket containing each answer.
Duan and Pettie~\cite[Theorem~3.3]{DuanPettie2009BottleneckProducts}
balance \(r n^\omega\) for multiplication against \(n^3/r\) for work
within buckets by taking \(r=n^{3/8}\). We take \(r=n^{3/8-\delta}\)
for a small \(\delta>0\). This saves a factor \(n^\delta\) on the
products but makes scanning \(n/r\) candidates per answer too expensive.

We run parallel binary searches within the buckets. Each pair
\((i,j)\) now has its own threshold. Order the labels \(k\) in row
\(i\) by \(A_{ik}\) and in column \(j\) by \(B_{kj}\). The test asks
whether the two prefixes ending at the threshold share a label.
At the least feasible rank, the newly added label is a witness.
We split each list into chunks and use ordinary products to handle
complete chunks. The difficulty is to test the two remaining partial
chunks for a common label.

Call the two underlying chunks a requested pair. If a label occurs
in both chunks of many requested pairs, we solve those requests
together by a smaller matrix product. We test all candidate labels
there, since the frequent label itself may fall outside the prefixes.
Repeating this step leaves few triples consisting of a requested
pair and a common label. How can we find them cheaply?

View the left and right chunks as rows and columns. For each row
\(i\) and label \(k\) in it we seek the columns requested by \(i\)
that contain \(k\). Divide the columns into \(O(n^{0.62})\) panels
of size at most \(\ceil{n^{0.38}}\) and group the rows by color.
For each panel we form two Boolean matrices. The first marks
\((h,j)\) if some row of color \(h\) requests column \(j\). The
second marks \((j,k)\) if column \(j\) contains \(k\). Their product
at \((h,k)\) counts columns passing both tests. We query this entry
for the color \(h\) of row \(i\). A zero rules out the entire panel.
On a positive answer we scan only the requests of
\(i\) in the panel and check whether \(k\) lies in both prefixes.
We choose the colors to limit false matches caused by other rows
and the panels to limit the total length of the scans.

There are at most \(n^2\) row--label incidences across all buckets.
At \(O(n^{0.001})\) time per query, testing every panel for each
incidence costs \(O(n^{2.621})\) per round, below \(n^{21/8}\).
With \(n^{0.63}\) colors each panel product has shape
\((0.63,0.38,1)\). Writing out all these products would already
cost exponent \((3/8-\delta)+0.62+0.63+1=21/8-\delta\).
With \(O(n^{1.63-\sigma})\) preprocessing per product we can afford
a polynomial number of batches of \(n^{0.63}\) colors each. The extra
colors reduce false matches enough to save a polynomial factor on
the scans as well.

\paragraph{Entry queries for ordinary products.}
For outer exponents \(x,z>0\), define
\[
 \alpha(x,z)=\frac{xz}{x+z}.
\]
By~\eqref{eq:curve}, this is the largest \(y\) for which
\(\omega(x,y,z)=x+z\). The dual exponent is \(\alpha=\alpha(1,1)=1/2\).

\begin{theorem}[Ordinary entries]\label{thm:entry}
Fix \(x,z,\xi>0\). There are \(\sigma,\tau>0\) such that,
for \(0<y\le\alpha(x,z)+\tau\),
the ordinary product of Boolean inputs of shape \((x,y,z)\)
admits deterministic preprocessing in \(O(n^{x+z-\sigma})\) time
and exact adaptive entry queries in \(O(n^\xi)\) time each.
\end{theorem}

In the square algorithm \(0.38<\alpha(0.63,1)=0.63/1.63\),
so Theorem~\ref{thm:entry} applies with \(\xi=0.001\).
For \(x=z=1\), how large can \(y\) be if we require truly subquadratic
preprocessing and \(O(n^\xi)\) time per query for any prescribed
\(\xi>0\)? Alman and Vassilevska Williams~\cite[Theorem~24]{alman-williams-2026}
give this guarantee for \(y<\log_{10}(4)/5\approx 0.12\).
Alman, Nogler and Vassilevska Williams~\cite[Theorems~5.8(iii) and~6.2]{alman-nogler-williams-2026-matrix-data-structures}
raise the threshold to about \(0.19\).
At \(y=1/2\) their preprocessing and query exponents are approximately
\(1.9997\) and \(0.4997\), respectively. They also give query time
\(O(n^{1/2-\gamma})\) with truly subquadratic preprocessing for
\(1/2<y\le 0.5012\) and some \(\gamma=\gamma(y)>0\)%
~\cite[Theorems~7.4 and~7.5]{alman-nogler-williams-2026-matrix-data-structures}.
Theorem~\ref{thm:entry} reaches \(y=1/2\) for every \(\xi>0\).
The preprocessing saving \(\sigma\) and extra width \(\tau\) may
both shrink with \(\xi\).

Section~\ref{sec:search} proves Theorem~\ref{thm:main} using the entry
theorem, which we prove in Section~\ref{sec:decoder}.
Appendix~\ref{sec:general} proves Theorem~\ref{thm:rect}.
Appendix~\ref{sec:applications} gives applications, including a faster
algorithm for all-pairs lowest common ancestors in DAGs.

\paragraph{Bounds of matrix multiplication.}
A cost of exponent \(t\) means \(O(n^{t+\nu})\) for every fixed
\(\nu>0\). The exponent \(\omega(x,y,z)\) is symmetric in its arguments.
For \(0<y\le\min\{x,z\}\), Uzna\'nski~\cite[Theorem~1.1]{uznanski-2026-rectangular-polynomial-products}
gives the upper bound in
\begin{equation}\label{eq:curve}
 \omega(x,y,z)=
 \begin{cases}
 x+z & y\le\alpha(x,z),\\
 (xy+xz+yz)^2/(4xyz)&y>\alpha(x,z).
 \end{cases}
\end{equation}
Vassilevska Williams~\cite[Theorem~1]{vassilevska-williams-2026-sharp-rectangular}
gives the matching arithmetic lower bound. We use only the upper
bound. In particular \(\omega(1,1,1)=9/4\) and each partial derivative there
is \(3/4\). We recall the implementation with fixed exponent slack
in Section~\ref{sec:decoder}.

\section{Finding the witnesses}\label{sec:search}

Set \(p=3/8\) and \(q=5/8\). We use the identities
\[
              p+q=1,\qquad p+\omega=2+q=21/8 .
\]
Fix \(\gamma=0.05,\ u=0.005\). Use Theorem~\ref{thm:entry} for
\((q+u,p+u,1)\) with query exponent \(0.001\) and preprocessing
saving \(\sigma>0\). Choose \(0<\kappa<\min\{u,\sigma\}/10\) and then
a sufficiently small \(0<\delta<\kappa/10\). These last choices let
us ignore small rounding and batching losses.

\subsection{From values to two short lists}

Sort both inputs together, breaking ties by position. Use \(A,B\)
for the ranks, since the inverse map to keys preserves both extrema.
Call the shared index \(k\) a label. Write \(\ind{\mathcal E}\) for
the indicator of a condition \(\mathcal E\).
Following the value partition of Duan and Pettie~\cite[Section~3]{DuanPettie2009BottleneckProducts},
divide the sorted ranks into \(O(n^{p-\delta})\) consecutive buckets
of at most \(\ceil{n^{1+q+\delta}}\) occurrences each. At the last
rank \(t\) of every bucket, compute the ordinary product \(A_{\le t}B_{\le t}\),
where \((A_{\le t})_{ik}=\ind{A_{ik}\le t}\) and
\((B_{\le t})_{kj}=\ind{B_{kj}\le t}\).
Assign each output to the first bucket with positive count.
These products cost exponent \(21/8-\delta\).

Within the assigned bucket, binary search the least feasible rank for
each output. In one round every pair asks about its own threshold.
As in the range-disjointness reduction of Duraj et al.~\cite[Theorem~21]{duraj-kleiner-polak-williams-2019-range-triangles},
the test asks whether two sorted lists, one at the row and one at the
column, have intersecting eligible prefixes. We have at most \(n^2\)
tests across all buckets per round. The least feasible rank identifies
an occurrence and hence a witness.

Split each row's and column's current bucket list into chunks of
\(s=\ceil{n^{q+\delta}}\) entries with a possible short end.
There are \(O(n)\) chunks on each side per bucket. At any threshold
the eligible labels on either side consist of
\begin{enumerate}
\item a mask containing all earlier buckets and all completed chunks
of this list in the current bucket, and
\item a prefix of at most one more chunk.
\end{enumerate}
There are \(O(n)\) masks. Full products test mask against mask.
For prefixes round the length down to a multiple of
\(w=\ceil{n^{q-\delta^2}}\). We use intersection counts of rounded
prefixes and scan the fewer than \(2w\) leftovers against the entire
opposite eligible set. Store ranks and chunk membership for these
tests. The scans cost exponent \(21/8-\delta^2\) in total.

There are \(O(n^{1+v})\) rounded prefixes per side, where
\(v=\delta+\delta^2\). For mask against prefix use full products
in both directions. Since
\[
          \omega(1+v,1,1)=\omega+3v/4+O(v^2)<\omega+\delta,
\]
the total exponent is below \(21/8\). Expanding both sides at once
would lose this saving. The rest of the proof treats precisely the
tests between two chunk prefixes.

\subsection{Removing rectangles}

In each bucket let \(i,j\) index left and right chunks, respectively.
Let \(I_k,J_k\) be the sets of left and right chunks containing
label \(k\). First handle all labels with either degree above
\(n^{q+\kappa}\). There are \(O(n^{1+\delta-\kappa})\) such labels per
bucket by its size bound. Restrict the rounded prefix indicators
to these labels and compute all their intersections. The exponent
per bucket is at most \(\omega(1+v,1-\kappa/2,1+v)<\omega\) for sufficiently
small \(\delta\), since the middle derivative at the square is
positive. Delete these labels, retaining the prefix boundaries.

Write \(X,Y\) for the remaining incidence matrices, with
\(X_{ik}=\ind{i\in I_k}\) and \(Y_{kj}=\ind{j\in J_k}\). Let \(V\)
be the Boolean matrix of outstanding requests in this bucket and
round. Each chunk identifies its original list, so no pair repeats.
Write \(\nnz(M)\) for the number of nonzero entries of a matrix \(M\).

Consider a triangle \(V_{ij}X_{ik}Y_{kj}=1\). Its label \(k\)
is a possible witness, subject to the two prefix tests. Our strategy
is to remove entire rectangles of requests until we can afford
to list every remaining triangle.
While some \(I_k\times J_k\)
contains at least \(n^{2q-\gamma}\) requests, solve all requests in
that rectangle and remove them. Two bounds explain the stopping rule.
\begin{itemize}
\item At most \(n^{2-2q+\gamma}=n^{0.8}\) rectangles are selected
over all buckets, by charging requests once.
\item At termination the total number \(T_*\) of triples
\((i,k,j)\) with \(V_{ij}X_{ik}Y_{kj}=1\) is at most
\[
              O(n^{p-\delta+1+2q-\gamma})=O(n^{21/8-\delta-\gamma}),
\]
by summing the stopping threshold over all buckets and labels.
\end{itemize}

Write \(M_{I,J}\) for a submatrix on rows \(I\) and columns \(J\),
with \({:}\) denoting all indices. Initialize the counts by computing
\(X^\top V\) and taking rowwise inner products with \(Y\). For a selected
rectangle \(I\times J\) the decrements are the rowwise inner products
of \(X_{I,:}^\top V_{I,J}\) with \(Y_{:,J}\). Subtract before clearing the
rectangle. To answer its requests multiply the local rounded prefix
indicators over \emph{all} remaining labels. The label selecting the
rectangle may lie above the requested threshold.

Initialization costs exponent \(\omega\) per bucket. Each selection,
including scanning counts, updating them and answering the requests,
costs at most exponent \(\omega(q+\kappa+v,1,q+\kappa+v)\) by symmetry.
This fits because
\[
       0.8+\omega(q,1,q)=0.8+(1+q/2)^2<2.53<21/8,
\]
and the permitted perturbations keep the sum below \(21/8\).

\subsection{Searching groups of columns}

We will list the \(T_*\) triples and compare their ranks with the
thresholds. Write \(N_V(i)=\{j:V_{ij}=1\}\) and
\(N_X(i)=\{k:X_{ik}=1\}\). For each \(k\in N_X(i)\)
we seek \(N_V(i)\cap J_k\). If \(|N_V(i)|>n^{q+2\kappa}\), simply enumerate
\(J_k\) for every \(k\in N_X(i)\) and check membership in \(N_V(i)\).
Globally there are at most \(n^{2-q-2\kappa}\) such rows, so this costs
exponent at most \(21/8+\delta-\kappa\). Remove them.

We merge rows into colors and divide the columns into groups called
panels. To see why we merge rows, suppose we use \(n^{0.63}\) colors.
With \(n^{0.62}\) panels per bucket and \(n\) labels, the total number
of entries in the panel products has exponent
\[
            (3/8-\delta)+0.62+0.63+1=21/8-\delta .
\]
The preprocessing saving lets us use more colors, reducing the
number of false matches we have to examine.
We use the following deterministic averaging rule twice.

\begin{lemma}\label{lem:color}
Given \(m\) pairs of nonnegative vectors \(\mathbf u_i,\mathbf v_i\) of length \(d\),
one can color the indices with \(D\) colors, a power of two, so that
the sum of \(\langle\mathbf u_i,\mathbf v_j\rangle\) over distinct indices of
equal color is at most \(1/D\) times its sum over all distinct indices.
The cost is \(O(md(1+\log D))\) for polynomially bounded integer data.
\end{lemma}
\begin{proof}
Bisect each class repeatedly. Place its members one at a time on the
side incurring less weight against previous members, counting both
directions. This charges at most half the total. Two vector sums on
each side suffice. Process only nonempty classes.
\end{proof}

\paragraph{Row colors.}
Compute \(Z=VY^\top\), so \(Z_{ik}=|N_V(i)\cap J_k|\). Use
Lemma~\ref{lem:color} with the rows of \(X,Z\) and the next power
of two at least \(n^{q+u+4\kappa}\) colors. Denote the coloring by \(\chi\).
A requested column of another row of the same color can cause a
false match. Count all possible matches with multiplicity by
\[
        W_{hj}=\sum_{i':\,\chi(i')=h} V_{i'j},
        \qquad H_{ij}=(XY)_{ij}W_{\chi(i),j}.
\]
The terms with \(i'=i\) sum to \(T_*\) or less across buckets.
With \(\deg_V(j)=\sum_i V_{ij}\), the terms with \(i'\ne i\) in
one bucket sum to at most
\begin{equation}\label{eq:row}
 n^{-q-u-4\kappa}\sum_k |I_k|\sum_{j\in J_k}\deg_V(j)
                  = O(\nnz(V)n^{q+\delta-u-3\kappa}).
\end{equation}
Indeed the sum before coloring bounds the weight of all row pairs.
Use \(|I_k|\le n^{q+\kappa}\), then sum over the at most \(s\) labels
of each right chunk. Forming \(Z,H\) costs exponent \(\omega\)
per bucket.

\paragraph{Column panels.}
Color columns using the columns of \(H,V\) and the next power of
two at least \(n^{q-u}\) colors. Subdivide each color into panels
of length at most \(\ceil{n^{p+u}}\), giving \(O(n^{q-u})\) panels.
Write \(\mathcal P(j)\) for the panel of \(j\). By Lemma~\ref{lem:color},
\begin{equation}\label{eq:load}
  \sum_{i,j} H_{ij}|N_V(i)\cap\mathcal P(j)|
   \le \big(1+n^{-q+u}\max_i|N_V(i)|\big)\sum_{i,j}H_{ij}
   = O(n^{u+2\kappa})\sum_{i,j}H_{ij}.
\end{equation}
The one accounts for the column itself. Subdivision only helps.

\paragraph{Queries and scans.}
Let \(U_{hj}=\ind{W_{hj}>0}\). For each panel \(\mathcal P\), build an entry
structure for the product indexed by colors \(h\) and labels \(k\),
\[
          (U_{:,\mathcal P}Y_{:,\mathcal P}^\top)_{hk}
          =\sum_{j\in\mathcal P}U_{hj}Y_{kj}.
\]
Batch colors into \(O(n^{4\kappa})\) sets of \(O(n^{q+u})\) rows.
This gives exactly the shape \((0.63,0.38,1)\). The preprocessing
exponent, including the factors, is
\[
      (p-\delta)+(q-u)+4\kappa+(q+u+1-\sigma)=21/8-\delta+4\kappa-\sigma<21/8.
\]
The matrix \(U\) and scan lists can be formed in one pass over \(V\)
after initialization.

For every \(i\) and \(k\in N_X(i)\) query \((\chi(i),k)\) in every panel.
Across all buckets there are at most \(n^2\) such incidences, so
query time has exponent \(2+q-u+0.001<21/8\).
For a positive answer scan \(N_V(i)\cap\mathcal P\), checking membership in
\(J_k\). Every triple is found. Each scan has at least one witnessing
tuple \((i,k,i',j)\) counted in \(H_{ij}\). The tuple determines the
query, so \eqref{eq:load} bounds the scan time. By \eqref{eq:row}
and the bound on \(T_*\), the two resulting exponents are
\[
          21/8-\delta-\gamma+u+2\kappa,\qquad 21/8+\delta-\kappa ,
\]
both below \(21/8\).

This proves Theorem~\ref{thm:main} assuming Theorem~\ref{thm:entry}.
There are logarithmically many rounds and only finitely many strict
gaps. Choose the ordinary multiplication slacks and final saving
smaller than the applicable gaps.

\section{From ordinary multiplication to fast entry queries}
\label{sec:decoder}

A bilinear formula encodes the two inputs separately by linear maps,
takes pairwise products of the encoded scalars, and uses a linear
map, the decoder, to recover the answer. Our goal is to read very
few coordinates of the raw product vector for each requested entry.
We can afford some auxiliary linear forms of this vector if each
query also reads very few of those forms.

\paragraph{Arithmetic.}
For any fixed positive shape \((x,y,z)\) and slack \(\nu>0\) we can use a
rational formula with rank and full evaluation cost of exponent
at most \(\omega(x,y,z)+\nu\). Indeed the characteristic-zero asymptotic rank
bound in~\cite[Section~1 and Lemma~6.1]{uznanski-2026-rectangular-polynomial-products}
holds over the rationals by extension invariance. Round the exponents
slightly upwards to rationals of denominator \(D\), and fix a
sufficiently large power of the format with base \(2^D\) whose rank
meets the bound with slack to spare. Such an identity can also be
found by enumerating powers and rational formulas and testing them
on basis inputs. Take tensor powers and pad to the next power.
Each leg dimension is at most the rank by flattening, so applying
the fixed maps one axis at a time fits the bound.

Only finitely many fixed formulas occur. After fixing them all,
choose a prime dividing none of their denominators and work throughout
the recursion modulo the same power of it, larger than every
required integer count. All denominators are units.
This costs \(O(\log n)\) bits per scalar. The intermediate products
below work on arbitrary inputs in this ring, and final counts are
exact. All index operations use logarithmic-size words as well.

\subsection{Short access to a tensor product of decoders}

We adapt the work register in the proof of OpenAI's
Lemma~8.2~\cite[pp.~31--32]{openai-2026-exact-matrix-exponents}.
That lemma separates a sparse decoder from a low-rank correction.
For queries, a dense combination of the correction coordinates can
still be expensive. We stop at the first exceptional coordinate and
bound the number of distinct stopping points. For related bounds
on Kronecker product rigidity see~\cite[Theorem~4]{kivva-2021-kronecker-rigidity}.

\begin{lemma}\label{lem:access}
For every \(\beta>0\) there exist \(K\in\mathbb N\) and \(\Delta>0\)
with the following property. Let \(T=2^{Kt}\) and
\(M=M_1\otimes\cdots\otimes M_K\), with each \(M_i\) of side \(2^t\)
over the ring above. For large \(t\) and any vector \(\mathbf v\) of length \(T\),
storing at most \(T^{1-\Delta}\) linear forms of \(\mathbf v\) lets us express
each entry of \(M\mathbf v\) as a linear combination of at most \(T^\beta\)
input and stored values in total. All coefficient lists can be built
independently of \(\mathbf v\) in \(O(T^4)\) operations.
\end{lemma}
\begin{proof}
An index has \(K\) registers of \(t\) bits. Apply \(M_1\) to the
first register. For \(i=2,\ldots,K\), exchange registers \(1,i\)
and apply \(M_i\) to the first. Undo the final cyclic permutation
by reindexing. Thus each other register participates in just one
exchange.

A bit swap exchanges the letters \(01,10\). On these two coordinates
apply in order
\[
 \begin{pmatrix}1&1\\0&1\end{pmatrix},\quad
 \begin{pmatrix}1&0\\-1&1\end{pmatrix},\quad
 \begin{pmatrix}1&1\\0&1\end{pmatrix},\quad
 \operatorname{diag}(1,-1).
\]
The other letters are fixed. Perform each of the four operations
across all \(t\) positions before starting the next. In a shear
stage each changed bit of register \(i\) moves in the same direction.

Before and after each shear store every value for which the number
of ones in register \(i\) differs from \(t/2\) by more than \(\rho t\).
The fraction is at most \(2\exp(-2\rho^2 t)\) by the binomial tail.
For fixed \(K,\rho>0\) the total is at most \(T^{1-\Delta}\)
for some \(\Delta>0\).

Expand an output backwards, stopping each path at its first stored
value or the input. In a shear with both ends inside the weight band
at most \(2\rho t\) bits change. Hence every register other than
the first is within Hamming distance \(6\rho t\) of its final value,
except possibly the register of the last, interrupted exchange.
Counting the first and this exceptional register freely, the number
of distinct stopping points is at most
\[
           O(K^2)2^{2t}
             \left(\sum_{j=0}^{\lfloor 6\rho t\rfloor}\binom{t}{j}\right)^{K-2}.
\]
Choose \(K>4/\beta\), \(K\ge3\), then \(\rho>0\) small enough.
The binomial sum has base-two exponent at most
\(6\rho\log_2(e/(6\rho))t+o(t)\), which proves the claim.
We count distinct addresses because coefficients can be combined
in advance. Propagate dense coefficient arrays once to obtain the
stored forms and again replacing each stored value by a fresh
variable. This uses \(O(KT^3)\) operations and produces the
desired lists.
\end{proof}

\subsection{Reducing the query exponent}

\begin{proof}[Proof of Theorem~\ref{thm:entry}]
First take rational \(x,z\) and put \(y=\alpha(x,z)\), \(S=x+z\).
We maintain a bilinear circuit over the ring with data-independent
addresses for prescribed queries. Let \(S-\sigma_0\) and \(\xi_0\)
be its preprocessing and query exponents, with \(\sigma_0>0\).
Direct dot products give \(\xi_0=y\) since \(y<\min\{x,z\}\).
Fix \(0<\mu<\xi/8\). We reduce the query exponent to at most
\((1-\theta)\xi_0+\theta\mu\) for a fixed small \(\theta>0\).

Use Lemma~\ref{lem:access} with
\(\beta=\mu/(S+1)\), giving \(K,\Delta\).
Let \(0<\eta<1\) be a rank slack to be chosen last. Take an
ordinary formula on shape \((x,y,z)\) with base \(n^{\theta/K}\)
and rank at most \(n^{(S+\eta)\theta/K}\) for sufficiently large \(n\).
Pad the decoder with zero rows and columns to side \(2^t\),
the next power of two above this bound. Its \(K\)-fold tensor
power has
\[
                   T=2^{Kt}=n^{(S+\eta)\theta+o(1)}
\]
raw products, allowing zeros. It multiplies blocks at scale
\(n^\theta\), up to constant padding. The rank slack is chosen
independently of \(K,\Delta\) because the lemma works for
\emph{every} decoder of this size.

Partition the matrices into \(n^{\theta x}\) by \(n^{\theta y}\) and
\(n^{\theta y}\) by \(n^{\theta z}\) blocks, with the corresponding integer
tile dimensions. Substitute blocks for scalars in this formula.
This is valid because every product multiplies a left input by
a right input, in order. Each raw result \(P_iQ_i\) is a product
of shape \((1-\theta)(x,y,z)\). Apply the old structure to all \(T\)
of them. The total preprocessing exponent is at most
\[
             (S+\eta)\theta+(1-\theta)(S-\sigma_0)
                       =S+\eta \theta-(1-\theta)\sigma_0 .
\]

For each stored form of Lemma~\ref{lem:access} compute its values at
every within-block position by one product
\[
       \sum_{i=1}^T c_i P_iQ_i
        =[\,c_1P_1\mid\cdots\mid c_TP_T\,]
           \begin{bmatrix}Q_1\\ \vdots\\Q_T\end{bmatrix}.
\]
The idea of aggregating many middle blocks in a rectangular product
also appears in~\cite[Lemma~4.2]{alman-nogler-williams-2026-matrix-data-structures}.
Here the extra inner dimension costs only \(O(\theta^2)\) in exponent.
Indeed let \(x'=(1-\theta)x,\ z'=(1-\theta)z\) and
\(y'=(1-\theta)y+(S+\eta)\theta\). For small \(\theta\), \(y'<\min\{x',z'\}\), and
\eqref{eq:curve} gives
\[
 \omega(x',y',z')-x'-z'
       =\frac{(y'(x'+z')-x'z')^2}{4x'y'z'}=O_{x,z}(\theta^2)
\]
uniformly for \(\eta<1\). Multiplying by the number of stored
forms gives total exponent at most
\[
            S-\Delta S \theta+\eta \theta+O_{x,z}(\theta^2).
\]
Even constructing all lists and applying dense input maps
at each within-block position fits exponent
\(4(S+1)\theta+(1-\theta)(y+\max\{x,z\})\).

Choose \(\theta>0\) so small that this last exponent is below \(S\)
and the quadratic term is below \(\Delta S \theta/2\). This choice
is independent of the old saving \(\sigma_0\). Now choose
\(\eta\) so that \(\eta \theta\) fits strictly inside both remaining
margins. Thus preprocessing retains a positive saving.

To answer an entry, read its coefficient list and use the same
position inside each indicated stored or raw block. At most
\(T^\beta\le n^{\theta\mu+o(1)}\) accesses suffice, yielding
query exponent at most \((1-\theta)\xi_0+\theta\mu\).
Repeat a fixed number of times until this is below \(\xi/2\).
The saving may shrink at each step but stays positive.
All addresses for prescribed queries are independent of the inputs,
and each multiplication pairs linear forms on separate inputs.

Finally, if the resulting saving is \(\sigma_*\), split a wider
middle dimension into at most \(O(n^\tau)\) pieces at width
\(n^{\alpha(x,z)}\) and sum their answers. Take
\(0<\tau<\min\{\sigma_*,\xi\}/2\). Smaller widths use padding.

For real \(x,z\), the choices of \(K,\Delta,\theta\), number of steps,
rank slacks and positive savings can be made uniformly in a small
neighborhood. Indeed, take the same strict margins with a little
room to spare. The displayed quadratic estimate is uniform there,
and only finitely many continuous inequalities are involved.
Choose nearby rational upper bounds on \(x,z\) with total increase
smaller than half the final saving. Their harmonic width can only
increase. Padding proves the stated result.
\end{proof}

\section*{AI disclosure}
I obtained the results of this paper in cooperation with OpenAI Codex
(GPT-6). The model also assisted in preparing the manuscript. I take
full responsibility for its contents.

\begingroup
\small

\endgroup
\appendix
\section{Rectangular min--max products}\label{sec:general}

\noindent\textbf{Theorem~\ref{thm:rect} (restated).}
\emph{For every fixed \(a,b,c>0\), we can compute the min--max product
of \(n^a\times n^b\) and \(n^b\times n^c\) matrices and a witness for
each entry in deterministic worst-case time
\(O(n^{(a+b+c+\omega(a,b,c))/2-\varepsilon})\) for some
\(\varepsilon=\varepsilon(a,b,c)>0\).
For each fixed \(0<\lambda\le1\), one algorithm and one saving
\(\varepsilon_\lambda>0\) suffice for all dimensions with
\(N=\max_i n_i\ge2\) and \(\min_i n_i\ge N^\lambda\), taking
\(n=N\) and \((a,b,c)=(\log_N n_1,\log_N n_2,\log_N n_3)\).}

We first derive the sparse product bound used below for chunk lists.

\begin{corollary}[One sparse factor]\label{cor:sparse}
Fix \(x,z,\xi>0\). For some \(\sigma,\tau>0\) and every
\(0<y\le\alpha(x,z)+\tau\), let \(P,Q\) be Boolean matrices of sizes
\(n^x\times n^z\) and \(n^z\times n^y\). Given \(P\) by its support
\(\mathcal S\), we can compute \(PQ\) deterministically in
\(O(n^{x+z-\sigma}+|\mathcal S|n^\xi)\) time.
\end{corollary}
\begin{proof}
Fix \(Q\) and query \(UQ^\top\) on \(\mathcal S\) by Theorem~\ref{thm:entry}.
For fixed queries the circuit in Section~\ref{sec:decoder} is linear
in \(U\) with fixed addresses. Since
\[
 \sum_{(i,k)\in\mathcal S}(UQ^\top)_{ik}=\sum_{i,j}U_{ij}(PQ)_{ij},
\]
transposing this circuit recovers \(PQ\) in time linear in its size%
~\cite[Corollary~7.8]{alman-nogler-williams-2026-matrix-data-structures}.
Use a modulus larger than \(\ceil{n^z}\) and shrink \(\tau,\sigma\)
so \(y+\max\{x,z\}\le x+z-\sigma\) to cover the dense arrays.
\end{proof}

\begin{proof}[Proof of Theorem~\ref{thm:rect}]
First fix the shape. Rescaling the base by a fixed power accommodates
exponents above one. Transpose so \(a\ge c\) and put
\[
 \omega_0=\omega(a,b,c),\qquad p=(a+b+c-\omega_0)/2,\quad
 q=b-p,\quad a_0=a-p,\quad c_0=c-p.
\]
Then \((a+b+c+\omega_0)/2=\omega_0+p=a+c+q\), and
\begin{equation}\label{eq:width}
             0<p\le\min\{b,c\}/2,\qquad p<\alpha(a_0,b).
\end{equation}
Indeed the deficit \(x+y+z-\omega(x,y,z)\) is nondecreasing in each
argument. On the curved part its first derivative in \(x\) is
\(\frac{yz}{4}(x^{-2}-(1/y-1/z)^2)\), strictly between zero and
one by the triangle inequalities on the reciprocals. The derivatives
agree with the flat branches at equality. The deficit is positive by
comparison with a smaller flat shape, and at most the smallest
dimension exponent. If \(b<a/2\), \(a_0>b\) suffices. Otherwise
increasing \(c\) to \(a\) gives \(p\le a/2-a^2/(8b)<a/2\), whence
\(b a_0-p(a_0+b)=b(a-2p)-p(a-p)>0\).

\paragraph{Buckets and prefixes.}
Use \(n^{p-\delta}\) as before, closing a bucket before either
matrix would exceed its own size divided by this number, rounded up.
Each nonfinal bucket fills a quota. This gives \(O(n^a),O(n^c)\)
chunks per bucket with the same \(s,w,v\) as before.
Take \((x,z)=(a,c)\) or \((c,a)\). Expanding only side \(x\) costs
less than \(\omega_0+\delta\) per bucket if \(\partial_1\omega(x,b,z)<1\),
since \(v=\delta+\delta^2\). Otherwise
\(\min\{b,z\}\le\alpha(x,\max\{b,z\})\) and \(\omega_0=x+\max\{b,z\}\).
Use \(O(n^v)\) tiles at the unexpanded dimensions.
If \(b<z\), use Theorem~\ref{thm:entry} with query exponent \(q/4\).
If \(z<b\), replace rounded prefixes by their disjoint blocks
of length \(w\), then sum counts along each list. The support
has size \(O(n^{x+q+\delta})\), so use Corollary~\ref{cor:sparse}
with \(\xi=p/4\). Summing the counts costs exponent
\(x+z+v<\omega_0+\delta\) since \(z<b\).
Either method gives a fixed saving before choosing
\(\delta\).

For large labels the two degree cutoffs are \(n^{a_0+\kappa}\) and
\(n^{c_0+\kappa}\), giving middle exponent at most \(b-\kappa/2\).
At unexpanded dimensions use a full product if \(b>\alpha(a,c)\)
and Theorem~\ref{thm:entry} with \(\xi=q/4\) otherwise. The first
saves by positive middle derivative, the second by its preprocessing
bound. Choose \(\delta\) small enough to pay for \(O(n^{2v})\) tiles
after \(\kappa\) is fixed. The scans cost exponent \(a+c+q-\delta^2\).

\paragraph{Rectangles.}
Threshold \(n^{a_0+c_0-\gamma}\) gives at most \(n^{2p+\gamma}\)
selections and \(T_*=O(n^{a+c+q-\delta-\gamma})\).
Tile the two local outer sides to \(a_0,p\), using \(c_0\ge p\).
Both local products use a sparse factor of dimensions \(n^{a_0}\)
by \(n^b\), or its transpose, with support at most
\(O(n^{a_0+q+\delta})\) directly from the chunks.
By \eqref{eq:width}, Corollary~\ref{cor:sparse} with \(\xi=p/4\)
gives a saving \(\sigma_0>0\) from \(a_0+b\) independent of
\(\kappa,\delta\) for \(\delta<p/4\). Include dense arrays, partial
sums and dots by shrinking \(\sigma_0\). The number of tile pairs
is \(O(n^{c_0-p+4\kappa})\), so the total exponent is at most
\[
    2p+\gamma+c_0-p+4\kappa+a_0+b-\sigma_0=a+c+q+\gamma+4\kappa-\sigma_0 .
\]

\paragraph{Panels.}
First choose \(0<\gamma<\min\{\sigma_0,p\}/4\), then
\(0<u<\gamma/4\) so \(p+u<\alpha(a_0+u,b)\). Use
Theorem~\ref{thm:entry} at \((a_0+u,p+u,b)\) with \(\xi=u/4\)
and take \(\kappa,\delta\) sufficiently small as in Section~\ref{sec:search}.
Remove rows with more than \(n^{c_0+2\kappa}\) requests by direct
enumeration, costing exponent \(a+c+q+\delta-\kappa\).
Use exponents \(a_0+u+4\kappa\) for row colors and \(c_0-u\) for
panels. In \eqref{eq:row}, \(a_0\) replaces \(q\) in the color
count and cancels against the bound on \(|I_k|\). In
\eqref{eq:load}, \(c_0\) cancels against the row cutoff.
Thus both scan bounds carry over with \(a+c+q\) in place of \(21/8\).
For preprocessing and queries use \(p+(c_0-u)+(a_0+u)+b=a+b+c_0=a+c+q\).
By symmetry the auxiliary full products cost exponent \(\omega_0\)
per bucket. This proves the fixed-shape assertion.

\paragraph{Uniformity.}
Round dimension exponents and thresholds up to nearby rationals,
keeping the formulas and step counts fixed. Increasing a dimension
exponent by \(\nu\) costs at most a factor \(n^{\nu+o(1)}\) by tiling
and summing partial counts along the middle dimension. The finitely
many strict inequalities survive sufficiently small rounding.

The normalized shapes form the compact set
\(\{(a,b,c)\in[\lambda,1]^3:\max\{a,b,c\}=1\}\).
At each point choose slightly larger rational capacities as above.
By continuity of \(\omega(a,b,c)\), the saving remains bounded away
from zero on an open box with rational endpoints about the point.
Take a finite subcover and let \(\varepsilon_\lambda\) be its smallest
saving. Compare integer powers to find the first box containing the
input shape and run its algorithm. Pad the middle dimension with keys
larger than every input key so that witnesses remain valid.
\end{proof}

\section{Applications}\label{sec:applications}

\begin{corollary}[All-pairs lowest common ancestors]\label{cor:lca}
In an \(n\)-vertex DAG we can find one lowest common ancestor per pair,
or report that none exists, in deterministic time
\(O(n^{(3+\sqrt3)/2-\varepsilon})\) for some \(\varepsilon>0\).
\end{corollary}
\begin{proof}
For \(1/2<x<1\), Grandoni et al.~\cite[Theorems~4.5 and~4.9]{grandoni-et-al-2021-all-pairs-lca}
use transitive closure, one max--min product of shape \((1,x,1)\)
for chains and \(O(n^{1-x})\) Boolean products of that shape with
witnesses for antichains. At \(x_0=(1+\sqrt3)/4\), both product
bounds have exponent \(E=1+2x_0\) since \(\omega(1,x_0,1)=3x_0\).

Theorem~\ref{thm:rect} saves some \(0<\eta<E-2\) on the chain product
at \(x_0\). Take \(x=x_0+h<1\) with \(0<h<\eta\). Splitting the chains
into \(O(n^h)\) groups of size at most \(\ceil{n^{x_0}}\) and taking
entrywise maxima costs exponent \(E-\eta+h<E\). The antichain
exponent drops to \(1-x+\omega(1,x,1)=2+1/(4x)<E\) by~\eqref{eq:curve},
and closure costs exponent \(\omega<E\).
\end{proof}

\paragraph{Bottleneck paths and approximate distances.}
Write \(T=n^{(\omega+3)/2-\varepsilon}\) for sufficiently small
\(\varepsilon>0\). Applying Theorem~\ref{thm:main} to repeated max--min
squaring~\cite{DuanPettie2009BottleneckProducts} gives all widest-path
values in \(O(T)\) time.
For positive weights and \(0<\rho\le1\), the sum-to-max covering of
Bringmann, K\"unnemann and W\k{e}grzycki%
~\cite[Sections~2--3]{bringmann-kunnemann-wegrzycki-2019}
uses \(\widetilde O(1/\rho)\) min--max products to approximate a
min--plus product within \(1+\rho\). This gives strongly polynomial
time \(\widetilde O(T/\rho)\) in their unit-cost floating-point model,
also for directed all-pairs shortest paths by repeated squaring with
relative error \(O(\rho/\log n)\) per step.

\paragraph{Hamming distances and triangle counts.}
For the Boolean inputs of Theorem~\ref{thm:entry}, store the row and
column weights. Then \(d_H(u,v)=|u|_1+|v|_1-2u^\top v\) gives \(m\)
adaptive row--column Hamming distances in \(O(n^{x+z-\sigma}+mn^\xi)\)
total time.

Fix \(0<\delta<2\). In a tripartite graph with parts of sizes
\(n,n^{1/2+\tau},n\) and at most \(n^{2-\delta}\) listed outer edges,
we can count triangles through every edge in deterministic
\(O(n^{2-\varepsilon})\) time for some \(\tau,\varepsilon>0\).
Let \(A,B\) be the consecutive adjacency matrices and \(P\) the outer
one. Query \(AB\) on the support of \(P\) and compute \(PB^\top\)
and \(P^\top A\) by Corollary~\ref{cor:sparse}. The three products
count common neighbors for the three edge classes. Take \(\xi=\delta/2\)
and the smaller width extension, so the queries cost \(O(n^{2-\delta/2})\).

\end{document}